\documentclass[letterpaper, 10 pt, conference]{ieeeconf}
\IEEEoverridecommandlockouts

\usepackage{caption}
\usepackage{mathtools}
\usepackage{xcolor}
\usepackage{pdfpages}
\usepackage{algorithm}
\usepackage{algpseudocode}
\usepackage{graphicx}
\usepackage{subcaption}
\usepackage{balance}
\usepackage{cite}
\usepackage{graphics} 
\usepackage{epsfig} 
\usepackage{mathptmx} 
\usepackage{times} 
\usepackage{amsmath} 
\usepackage{amssymb}  

\newtheorem{proposition}{Proposition}

\newtheorem{assumption}{Assumption}

\newtheorem{corollary}{Corollary}

\newcommand{\revise}[1]{{\textcolor{black}{#1}}}

\title{\LARGE \bf
Interleaved Dynamic Games: 
\revise{Symmetric Feedback Policies for Asynchronous} Multi-Agent Sequential Decision-Making 
}
\author{Namwook Lee*, Jingqi Li*, Jason J. Choi, Claire J. Tomlin
\thanks{$^{1}$Namwook Lee and Claire J. Tomlin are with the University of California, Berkeley. Jingqi Li is with the Oden Institute for Computational Engineering and Sciences at the University of Texas at Austin. Jason J. Choi is with the University of California, Los Angeles.}
\thanks{*Equal contribution.}
\thanks{Corresponding author: Namwook Lee,  namwook0921@berkeley.edu}}

\begin{document}

\maketitle
\thispagestyle{empty}
\pagestyle{empty}

\begin{abstract}
\revise{
Feedback Nash and Stackelberg equilibria are two classical models of noncooperative dynamic games, but both assume synchronous action updates, and the Stackelberg model further imposes an asymmetric feedback structure in which the follower must observe the leader's current action. In this work, we propose the Interleaved Dynamic Game, in which agents update their actions one at a time, hold them between updates, and observe the intermediate (interleaved) state after each update. The model retains the sequential decision structure of Stackelberg games, yet its feedback structure is symmetric: all agents use policies of the same form, each depending only on actions already reflected in the measured state. With a known model and exact state measurements, these policies can be implemented from state observations alone. We develop a delayed dynamic programming solution for the feedback equilibrium in linear-quadratic (LQ) games, where each sub-step reduces to a single-agent minimization, and extend it to nonlinear games through iterative LQ approximations. We compare the proposed equilibrium with feedback Nash and Stackelberg solutions in an LQ lane-merge game and evaluate its robustness to decision-time mismatch in a nonlinear pursuit--evasion game, where it achieves lower exploitability than the Stackelberg baseline for most phase offsets.
}\end{abstract}

\section{Introduction}

Dynamic games are an effective formalism for multi-agent control problems in various fields, such as robotic motion planning \cite{lavalle2000robot}, autonomous driving \cite{hang2020human}, and air traffic control \cite{mitchell2005time}. Many of these multi-agent problems can be modeled as non-cooperative games, where each agent pursues individual objectives that may not align with those of others. Two widely studied formulations are the Feedback Nash Equilibrium (FNE) \cite{nash1950equilibrium, nash1951noncooperative,nash1953two,bacsar1998dynamic} and the Feedback Stackelberg Equilibrium (FSE) \cite{bacsar1998dynamic, von1953theory}, both defining equilibrium strategies where no agent has an incentive to deviate, as doing so would worsen their individual cost.

The Nash game model's assumption of simultaneous decision-making limits applicability in scenarios where agents naturally act in sequence. In contrast, the Stackelberg framework addresses this issue by introducing a hierarchical decision structure, where the leader selects an action and the follower reacts to the leader. This role asymmetry results in FSE solutions distinct from FNE solutions.

\revise{The FNE and FSE models impose specific timing and information assumptions. In an FSE, the follower must observe the leader's current action, and their roles are fixed in advance \cite{hu2024plays}. Both FNE and FSE also assume synchronous action updates. In practice, agents may update asynchronously due to clock mismatch or communication delays \cite{ding2016consensus,shao2018containment}, while actions may be uncommunicated and roles undefined. For example, neither of two approaching pedestrians is designated to yield \cite{khan2024leadership}. These settings motivate a model of sequential updates based on measured states.}

\revise{We propose the \textit{Interleaved Dynamic Game}, in which agents update one at a time, hold actions between updates, and observe intermediate (\textit{interleaved}) states. The model retains the sequential structure of Stackelberg games without asymmetric action dependencies: all agents use policies of the same form, depending only on actions already reflected in the measured state. With known dynamics and exact state measurements, these policies require no direct action observations. The resulting equilibrium follows the dynamic programming principle, like the FNE and FSE, but its policies take different inputs for different agents. For linear-quadratic (LQ) games, we extend delayed dynamic programming \cite{luenberger1971cyclic} to multiple agents. Since only one agent moves per sub-step, the recursion involves single-agent minimizations, ensuring existence and uniqueness under a strict convexity condition. We extend the method to nonlinear games through iterative LQ approximations.}

Finally, we present a comparative analysis of the interleaved equilibrium against traditional Nash and Stackelberg equilibria, \revise{showing how the outcome depends on the update order and on mistaken beliefs about it.}
\revise{We also show empirically that the resulting equilibrium is more robust to mismatches in agents' relative decision timing, exhibiting lower \emph{exploitability} under asynchronous action updates than Stackelberg baselines for most phase offsets. We measure normalized exploitability by numerically approximating the largest improvement in full-horizon running cost available to either agent through a unilateral deviation of a single action; intuitively, lower exploitability indicates less incentive to deviate from the current policy.}

\section{Related Works}
\textit{Computation methods for Nash and Stackelberg equilibria}. Computing equilibrium solutions for feedback Nash and Stackelberg games is generally challenging for problems with nonlinear dynamics and cost functions, primarily due to the non-convexity of the underlying optimization. Two main categories of constructive methods for these problems are Dynamic Programming (DP)-based approaches \cite{bacsar1998dynamic, mylvaganam2014approximate, xu2020adaptive} and Karush-Kuhn-Tucker (KKT) condition-based approaches \cite{laine2023computation, li2024computation}. In both methods, solutions developed for Linear Quadratic (LQ) games typically serve as the foundation for extending algorithms to more complex nonlinear games \cite{laine2023computation, li2024computation, fridovich2020efficient}. Consequently, we first solve our interleaved game model in the LQ setting and then extend the approach to general nonlinear games.

\textit{Determination of agent roles in Stackelberg games}.
Since solutions to Stackelberg games strongly depend on role assignments, existing research has focused on either inferring role assignments online or determining them offline. Online methods typically use Bayesian inference and filtering techniques to dynamically update leadership roles based on observed interactions \cite{tian2022safety, khan2024leadership}. Conversely, the approach proposed in \cite{hu2024plays} formulates the problem as a mixed-integer program solved offline, aimed at identifying role assignments that achieve socially optimal outcomes. Although these methods address role ambiguity effectively, the additional computational overhead from inference or optimization complicates their practical deployment. Moreover, inconsistent approaches adopted by different agents may allow the ambiguity issue to persist.

\textit{Games under incomplete information and partial observability}. Existing research has focused extensively on computing effective equilibrium solutions under partial or corrupted state observations \cite{peters2021inferring} and unknown objectives \cite{liu2023learning, li2023cost}. However, most of these works adopt the Nash game framework, in which agents do not require explicit knowledge of their opponents' actions to construct FNE strategies. Unlike FNE, which assumes simultaneous action updates, and FSE, which requires explicit knowledge of the leader's actions, our new game model yields feedback equilibrium policies that depend only on current and past states, thus alleviating the requirement of direct action observations.

\section{Background and Problem Statement}

\subsection{Background: Nash and Stackelberg equilibria}
\begin{figure*}[t!]
\centering
\includegraphics[width=\textwidth]{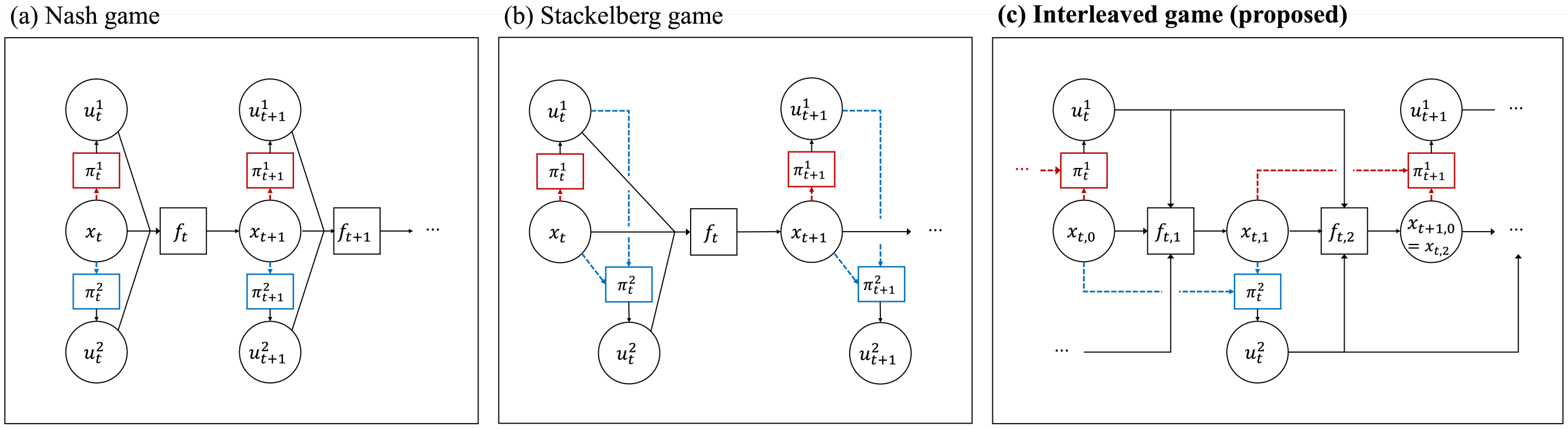}
\vspace{-3em}
\caption{\footnotesize Graphical explanation of the three games when there are two agents ($N=2$). Dashed arrows indicate the feedback structures of the first agent (red) and the second agent (blue) respectively. (a) In the Nash game, the feedback structure is symmetric and the actions are simultaneous. (b) In the Stackelberg game, the actions enter a common state transition, but the feedback structure is asymmetric, and the second agent (follower) requires knowledge of the first agent (leader)'s action. (c) In the proposed Interleaved Dynamic Game, the actions are asynchronous (alternating), but the feedback structure is symmetric.}
\label{fig:graph-explanation}
\end{figure*}
Consider an $N$-agent dynamic game, and let the integer $T$ represent the horizon of the game. Define $[N]:= \{1, 2, \dots, N\}$ and $[T]_0:= \{0, 1, 2, \dots, T\}$. For each agent $i \in [N]$ and each stage $t \in [T]_0$, we associate a state $x^i_t \in \mathbb{R}^{n_i}$ and a control input $u_t^i \in \mathbb{R}^{m_i}$. We have $m = \sum_{i=1}^N m_i$ and $n = \sum_{i=1}^Nn_i$. We also associate with each agent $i$ a terminal state $x_{T+1}^i \in\mathbb{R}^{n_i}$. We define the joint state and control at the stage $t$ as $x_t=[x_t^i]_{i=1}^N$ and $u_t:=[u_t^i]_{i=1}^N$, respectively. Moreover, we define $u_t^{i:j}:=[u_t^i,\dots,u_t^j]$ to represent the inputs of agents sequenced between agent $i$ and $j$. We consider the dynamics
\begin{equation}\label{eq:classical dynamics}
    x_{t+1} = f_t(x_t, u_t)
\end{equation}
where $f_t(x_t, u_t) : \mathbb{R}^n \times \mathbb{R}^m \rightarrow \mathbb{R}^n$ is assumed to be a differentiable function of $x_t$ and $u_t$.

A Nash equilibrium models a scenario where no agent can reduce its cost by unilaterally deviating from its chosen action. For each $t$, the \textit{stage-wise cost function} $l^i_t$ is defined as a function of the current action of the agent and the resulting state, $l^i_t(x_{t+1}, u^i_t) : \mathbb{R}^n \times \mathbb{R}^{m_i} \rightarrow \mathbb{R}$, and the \textit{cumulative cost} $J^i_t$ for agent $i$ is defined as $J^i_t(x_{t+1:T+1}, u^i_{t:T}) = \sum_{\tau=t}^T l^i_{\tau}(x_{\tau + 1}, u^i_{\tau})$. Define a feedback Nash policy for agent $i$ at the stage $t$ as $\hat{\pi}^i_t(x_t): \mathbb{R}^n \rightarrow \mathbb{R}^{m_i}$, $\forall i, t$.

Note that all agents make their decisions simultaneously based on the state information (Fig. \ref{fig:graph-explanation}(a)). At each stage $t$, we define agent $i$'s state-action function $\hat{Z}_t^i: \mathbb{R}^n\times \mathbb{R}^m \to \mathbb{R}$ and value function $\hat{V}_t^i: \mathbb{R}^n \to \mathbb{R}$:
\begin{equation}
\begin{aligned}
    \hat{Z}_t^i(x_t, u_t) =& l_t^i(x_{t+1},u^i_t) + \hat{V}_{t+1}^i(x_{t+1})\\
    \hat{V}_t^i(x_t) :=&  \hat{Z}_t^i(x_t, [\hat{\pi}_t^1(x_t), \dots, \hat{\pi}_t^N(x_t)]),\\
    x_{\tau+1} =& f_\tau(x_\tau,[\hat{\pi}_\tau^1(x_\tau), \dots, \hat{\pi}_\tau^N(x_\tau)]),\forall \tau
\end{aligned}
\end{equation}
A set of policies $\{\hat{\pi}_t^i\}_{i=1,t=0}^{N,T}$ constitutes a local \textit{feedback Nash equilibrium} (FNE) if there exists $\epsilon > 0$ such that:
\begin{equation}
\label{eq:nash_equilibrium}
\hat{Z}_t^i(x_t, [\hat{\pi}_t^i(x_t), \hat{\pi}_t^{-i}(x_t)]) \le \hat{Z}_t^i(x_t,[\tilde{u}_t^i, \hat{\pi}_t^{-i}(x_t)])
\end{equation} \textit{for all }$\tilde{u}^i_t \in \{u: \lVert u - \hat{\pi}_t^i(x_t) \rVert_2 \leq \epsilon\}$, $\forall i \in [N]$, $\forall t\in[T]_0$.

A Stackelberg game model instead considers a hierarchical decision-making framework,
where the leading agent makes a decision first, followed sequentially by the other agents. Each subsequent agent, upon instantly observing the actions of those who preceded them, makes their own decision. The feedback Stackelberg policy is defined as $\tilde{\pi}_t^i(x_t,u_t^{1:(i-1)}): \mathbb{R}^n\times \mathbb{R}^{\sum_{j=1}^{i-1} m_j}\to \mathbb{R}^{m_i}$. The decision-making process is illustrated in Fig. \ref{fig:graph-explanation}(b), which depicts the feedback structure in the Stackelberg game for $N=2$. Similar to \eqref{eq:nash_equilibrium}, we define the state-action function $\tilde{Z}_t^i$ and value function $\tilde{V}_t^i$ as
\begin{equation*}
    \begin{aligned}
        \tilde{Z}_t^i(x_t,[u_t^{1:(i-1)}, u_t^i]) :=& l_t^i(x_{t+1}, u_t^i) + \tilde{V}_{t+1}^i(x_{t+1})\\
        \tilde{V}_t^i(x_t):= & \tilde{Z}_t^i(x_t,[ \tilde{\pi}_t^1(x_t), \dots,\tilde{\pi}_t^i(x_t,u_t^{1:(i-1)})])\\
        x_{\tau+1} = & f_\tau\big(x_\tau, [\tilde{\pi}_\tau^1(x_\tau), \dots,\\
        & \quad \tilde{\pi}_\tau^N(x_\tau, u_\tau^{1:(N-1)})]\big),\ \forall \tau
    \end{aligned}
\end{equation*}
A set of policies $\{\tilde{\pi}_t^i\}_{t=0,i=1}^{T,N}$ constitutes a local \emph{feedback Stackelberg equilibrium} (FSE) if there exists $\epsilon>0$ such that
\begin{equation}
    \tilde{Z}_t^i(x_t^*,u_t^{(1:i)*}) \le \tilde{Z}_t^i(x_t^*, [u_t^{(1:i-1)*}, \tilde{u}_t^i])
\end{equation}
for all $\tilde{u}_t^i\in \{u: \|u-\tilde{\pi}_t^i(x_t^*,u_t^{(1:i-1)*})\|\le \epsilon\}$, $\forall t$, and $u_t^{i*} = \tilde{\pi}_t^i(x_t^*, u_t^{(1:i-1)*})$.

\subsection{Interleaved Dynamic Game Formulation}

\revise{In this section, we introduce the $N$-agent Interleaved Dynamic Game formulation. Let $T \in \mathbb{N}$ denote the horizon of the game. We begin by defining the states $x_{t, 0} \in \mathbb{R}^n$ which correspond to the state $x_t$ in the traditional Nash or Stackelberg games. Next, our model employs a sequential decision-making process, leading to the creation of \textit{interleaved states} $x_{t,i}$. Each interleaved state $x_{t,i}$ is a new state observed after agent $i$ updates its control for the $t$-th stage (Fig. \ref{fig:graph-explanation}(c)). In the Interleaved Dynamic Game, agents update sequentially, each conditioning on the interleaved state it observes, which yields feedback policies of a symmetric form across agents.}

We now formalize our game. Unlike the classical dynamics in \eqref{eq:classical dynamics}, we consider both the states and the interleaved states. We model the interleaved state dynamics as:
\begin{equation*}
\begin{split}
    x_{t,i} = f_{t,i}(x_{t,i-1}, [u_t^{1:i}, u_{t-1}^{i+1:N}]), i\in[N],\ \ \ \ \
    x_{t+1,0}  = x_{t,N},
\end{split}
\end{equation*}
where $f_{t,i}(x_{t,i-1}, [u_t^{1:i},u_{t-1}^{i+1:N}]) : \mathbb{R}^n \times \mathbb{R}^m \rightarrow \mathbb{R}^n$ is twice differentiable, with $m \coloneqq \sum^{N}_{i=1}m_i$, and $u^i_{-1}=0,\  \forall i\in[N]$.

Since each agent's cost is dependent on the interleaved state $x_{t,i-1}$ and actions $[u_t^{1:i},u_{t-1}^{i+1:N}]$, the interleaved game feedback policy of agent $i$ at stage $t$ can be defined as:
\begin{equation}
\label{eq:interleaved_feedback}
    u^i_t = \pi^i_t(x_{t,i-1}, u^{1:i-1}_t, u^{i+1:N}_{t-1}),
\end{equation}
where $\pi^i_t(x_{t,i-1}, u^{1:i-1}_t, u^{i+1:N}_{t-1}) : \mathbb{R}^n \times \mathbb{R}^{m - m_i} \rightarrow \mathbb{R}^{m_i}$. During agent $i$'s update at time $t$, agents $1$ through $i-1$ have already updated their $t$-th actions, so agent $i$ observes $u^{1:i-1}_t$. On the other hand, agents $i+1$ through $N$ have yet to update their $t$-th action, so agent $i$ observes their most recent actions, $u^{i+1:N}_{t-1}$. At each stage $t\in [T]_0$, player $i$ incurs the stage cost $l_t^i(x_{t,i},u_t^i):
\mathbb{R}^n\times\mathbb{R}^{m_i}
\rightarrow\mathbb{R}.$

Our goal is to find a set of policies
$\check\pi^i_t(x_{t,i-1}, u^{1:i-1}_t, u^{i+1:N}_{t-1})
: \mathbb{R}^n \times \mathbb{R}^{m - m_i} \rightarrow \mathbb{R}^{m_i}$
for all agents over the entire time horizon that results in a local feedback equilibrium. Given a feedback policy profile
$\check{\pi}=\{\check{\pi}_t^i\}_{t=0,i=1}^{T,N}$, define the
state-action cost-to-go $\check{Z}^i_t$ as
\begin{equation}\label{eq:state-action cost-to-go expression}
\begin{aligned}
\check{Z}_{t,i}&(x_{t, i-1}, u^{1:i}_t, u^{i+1:N}_{t-1}) =
    l_t^i(x_{t, i},u^i_t) +  \\ &\check{Z}_{t+1,i}(x_{t+1,i-1},
    u^{1:i}_{t+1}, u^{i+1:N}_{t}).
\end{aligned}
\end{equation}
with terminal condition
\begin{equation}
\check{Z}_{T,i}
(x_{T,i-1},u_T^{1:i},u_{T-1}^{i+1:N})
:= l_T^i(x_{T,i},u_T^i),
\end{equation}
where $u_\tau^j = \check\pi_\tau^j(x_{\tau,j-1}, u_{\tau}^{1:j-1}, u_{\tau-1}^{j+1:N})$, for all $\tau>t$, $j\in[N]$;
$u_t^j = \check\pi_t^j(x_{t,j-1}, u_{t}^{1:j-1}, u_{t-1}^{j+1:N})$, for all $i<j \le N$.

A set of policies $\{\check{\pi}_t^i\}_{t=0,i=1}^{T,N}$ constitutes a local \emph{feedback Interleaved equilibrium} (FIE) if there exists $\epsilon>0$ such that
\begin{equation}
\begin{aligned}
    &\check{Z}_{t,i}(x_{t,i-1}^*,[u_t^{(1:i)*}, u_{t-1}^{(i+1:N)*}])\\
    &\quad\le \check{Z}_{t,i}(x_{t,i-1}^*, [u_t^{(1:i-1)*}, \tilde{u}_t^i, u_{t-1}^{(i+1:N)*}])
\end{aligned}
\end{equation}
for all $\tilde{u}_t^i\in \{u: \|u-\check{\pi}_t^i(x_{t,i-1}^*,u_t^{(1:i-1)*}, u_{t-1}^{(i+1:N)*})\|\le \epsilon\}$, $\forall t$, and \textcolor{black}{$u_t^{i*} = \check{\pi}_t^i(x_{t,i-1}^*, u_t^{(1:i-1)*}, u_{t-1}^{(i+1:N)*})$}.

Unlike feedback Nash and Stackelberg equilibria, the interleaved equilibrium is defined over a complete sequence of past actions. In Section\textcolor{black}{~\ref{sec:main-results}}, however, we show that observing the interleaved states is sufficient to recover the equilibrium.

\section{Tractable Computation for Interleaved Equilibrium of Linear Quadratic Games}
\label{sec:main-results}

In this section, we derive the equilibrium of interleaved linear-quadratic games using dynamic programming. Unlike classical Nash and Stackelberg games, the delayed effect of agents' actions on interleaved states complicates the standard recursion. We therefore extend the delayed dynamic programming method in \cite{luenberger1971cyclic} to multi-agent dynamic games by using a state-action value function that captures the effect of prior actions. Despite this dependence, we show that the equilibrium admits a pure-state feedback policy depending only on the current and past states.

\subsection{Deriving the Interleaved Equilibrium Policy via Dynamic Programming with Delayed Action Effects}

Consider an $N$-agent interleaved game with linear time-varying dynamics:
\begin{equation}
\begin{aligned}
    &x_{t,i}
    = A_t^i x_{t,i-1}
    + \sum_{j=1}^{i} B_t^j u_t^j
    + \sum_{j=i+1}^{N} B_t^j u_{t-1}^j,\\
    &\qquad \forall i\in[N],\; t\in[T]_0,\\
    &x_{t+1,0} = x_{t,N}.
\end{aligned}
\label{eq:lq_interleaved_dynamics}
\end{equation}
At each stage $t\in[T]_0$, we associate with each agent
$i\in[N]$ a positive semidefinite quadratic stage cost:
\begin{equation}
    l_t^i(x_{t,i},u_t^i)
    =
    \frac{1}{2}
    \begin{bmatrix}
        x_{t,i}\\
        u_t^i
    \end{bmatrix}^{\!\top}
    \begin{bmatrix}
        Q_t^i & P_t^i\\
        P_t^{i\top} & R_t^i
    \end{bmatrix}
    \begin{bmatrix}
        x_{t,i}\\
        u_t^i
    \end{bmatrix}.
    \label{eq:quadratic_cost}
\end{equation}

Following the dynamic programming principle, we solve backward
from stage $t=T$ to $t=0$. Within each stage, we solve for the agents' policies in reverse order from \(i=N\) to \(i=1\). The delayed-action structure
in \eqref{eq:lq_interleaved_dynamics} implies that, when agent $i$
updates, its cost-to-go depends not only on the current interleaved
state $x_{t,i-1}$, but also on the already-updated actions
$u_t^{1:i-1}$ and the previous actions $u_{t-1}^{i+1:N}$ of agents
that have not yet updated.

Since the stage costs are quadratic and the interleaved dynamics
are linear, backward induction preserves a quadratic cost-to-go.
Specifically, define $z_t^i:=[x_{t,i-1}, u_t^{1:i-1}, u_{t-1}^{i+1:N}]$. 
Then, for agent $i$, the cost-to-go can be parameterized by some constant matrices
$\hat Q_t^i$, $\hat P_t^i$, and $\hat R_t^i$, which are distinct from the stage-cost matrices in \eqref{eq:quadratic_cost}, as
\begin{equation}
\begin{aligned}
    \check{Z}_{t,i}(z_t^i,u_t^i)
    ={}&
    \frac{1}{2}
    \Big(
        z_t^{i\top}\hat Q_t^i z_t^i
        +u_t^{i\top}\hat P_t^{i\top}z_t^i\\
    &\qquad +z_t^{i\top}\hat P_t^i u_t^i
        +u_t^{i\top}\hat R_t^i u_t^i
    \Big).
\end{aligned}
\label{eq:quadratic_cost_to_go}
\end{equation}

The first-order optimality condition is therefore
\begin{equation}
\begin{aligned}
    0
    = \nabla_{u_t^i}\check{Z}_{t,i}
    = \hat P_t^{i\top}z_t^i+\hat R_t^i u_t^i,
\end{aligned}
\end{equation}
\revise{which admits a unique minimizer when $\hat R_t^i\succ0$; given the positive semidefinite cost (10), this holds for all $(t,i)$ if $R_t^i+B_t^{i\top}Q_t^iB_t^i+P_t^{i\top}B_t^i+B_t^{i\top}P_t^i\succ0$, so that the equilibrium exists and is unique.} The resulting linear feedback policy is
\begin{equation}
    u_t^{i*} =
    -(\hat R_t^i)^{-1}\hat P_t^{i\top}
    \begin{bmatrix}
        x_{t,i-1}\\
        u_t^{1:i-1}\\
        u_{t-1}^{i+1:N}
    \end{bmatrix} :=\check{\pi}_t^i
    (x_{t,i-1},u_t^{1:i-1},u_{t-1}^{i+1:N}).
\label{eq:interleaved_feedback_policy}
\end{equation}
Repeating this recursion for $i=N,\ldots,1$ and
$t=T,\ldots,0$ yields the feedback interleaved equilibrium.
\revise{It differs from the simultaneous FNE of \eqref{eq:nash_equilibrium} in the information each agent uses when it decides. It is a finite-horizon, time-varying counterpart of the stationary feedback
Nash (Markov perfect) equilibria of infinite-horizon alternating-move
games~\cite{maskin1988theory}, with a physical state evolving between moves.}
The matrices $\hat Q_t^i$, $\hat P_t^i$, and $\hat R_t^i$ are
computed recursively by substituting the linear interleaved dynamics
and previously computed feedback policies into the quadratic cost-to-go\footnote{We provide the detailed recursion in the Appendix of this manuscript.}. 

\subsection{State-Only Implementation via Interleaved States}

\revise{In a feedback Stackelberg game, the follower observes the leader's action directly and chooses its action after the leader but before the common state transition. Consequently, no intermediate state reflects the leader's action. In the interleaved game, agents update one substep apart: when
agent $i$ moves, the latest actions of all other agents have already acted on
the measured state. We now show that (i) this removes the need for immediate
action observation, (ii) under a rank condition and a known model, measured
states replace action observation altogether, and (iii) the rank condition can
be weakened.
}

\textcolor{black}{Let $\mathbf{B}_t:=[B_t^1,\dots,B_t^N]$ and let
$w_{t,i}:=[u_t^{1:i},u_{t-1}^{i+1:N}]$. Collect the inputs active at
$(t,i)$, so that $x_{t,i}=A_t^ix_{t,i-1}+\mathbf{B}_tw_{t,i}$.
}

\begin{assumption}\label{ass:recon}
\textcolor{black}{Each agent knows $A_t^i$ and $\mathbf{B}_t$ for all $t,i$, including the timing
of the substeps, measures $x_{t,i}$ exactly, and knows the inputs held at the
start ($u_{-1}=0$, or one measured state before the game starts). Each $B_t^i$
has full column rank.
}\end{assumption}

\begin{proposition}[State-only implementation]\label{prop:recon}
\textcolor{black}{Under Assumption~\ref{ass:recon}: we have 
(a) $u_t^i$ is uniquely determined by $\{x_{0,0},\dots,x_{t,i}\}$ through
}\begin{equation}
\textcolor{black}{u_t^i=(B_t^i)^+\Big(x_{t,i}-A_t^ix_{t,i-1}-\sum_{j\ne i}B_t^j\bar u^j\Big),
\label{eq:seq}
}\end{equation}
\textcolor{black}{where $\bar u^j$ is the latest input of agent $j$, obtained recursively.
(b) If $\mathbf{B}_t$ has full column rank, two consecutive states suffice:
}\begin{equation}
\textcolor{black}{w_{t,i}=\mathbf{B}_t^+\big(x_{t,i}-A_t^ix_{t,i-1}\big).\label{eq:joint}
}\end{equation}
\textcolor{black}{In either case, substituting the result into~\eqref{eq:interleaved_feedback_policy}
reproduces the equilibrium closed loop. Under (b), agent $i$ needs only
$x_{t,i-1}$ and the state before it. For input-affine dynamics
$x_{t,i}=g(x_{t,i-1})+\mathbf{B}_tw_{t,i}$, as in Sec.~\ref{sec:phase}, the same
holds with $A_t^ix_{t,i-1}$ replaced by $g(x_{t,i-1})$.
}\end{proposition}
\begin{proof}
\textcolor{black}{(a) At $t=0$, $x_{0,1}=A_0^1x_{0,0}+B_0^1u_0^1+\sum_{j>1}B_0^ju_{-1}^j$ with
$u_{-1}$ known, so $u_0^1$ follows from~\eqref{eq:seq}; induction over the
substeps gives every subsequent input. (b) $\mathbf{B}_t^+\mathbf{B}_t=I$, and
the substep before agent $i$ moves supplies all of $u_t^{1:i-1}$ and
$u_{t-1}^{i+1:N}$.
}\end{proof}

\begin{corollary}[Rank-deficient inputs]\label{cor:rank}
\textcolor{black}{Drop the rank condition from Assumption~\ref{ass:recon}, and suppose instead
that $\mathcal N(B_t^j)\subseteq\mathcal N(B_{t+1}^j)$ for all $t,j$ (in
particular, $B^j$ constant). Let~\eqref{eq:seq} use the }Moore--Penrose
\textcolor{black}{pseudo-inverse, so that it returns the minimum-norm input $\bar u^j$ with
$B_t^j\bar u^j=B_t^ju^j$. Then substituting $\bar u^j$ for $u^j$
in~\eqref{eq:interleaved_feedback_policy} reproduces the equilibrium closed loop.
}\end{corollary}
\begin{proof}
\textcolor{black}{An input $u_t^j$ acts through $B_t^j$ for the rest of stage $t$ and through
$B_{t+1}^j$ until agent $j$ moves again. No stage cost involves another agent's
input. Hence, for $\nu\in\mathcal N(B_t^j)\subseteq\mathcal N(B_{t+1}^j)$,
replacing the held $u_t^j$ by $u_t^j+\nu$ changes no future state or cost, so
every agent's cost-to-go~\eqref{eq:quadratic_cost_to_go} is unchanged, and so is
its unique minimizer~\eqref{eq:interleaved_feedback_policy}. Since
$u^j-\bar u^j\in\mathcal N(B_t^j)$, the closed loop is the same.
}\end{proof}

\textcolor{black}{If the inclusion fails (e.g., a linearization whose input Jacobian loses rank in different directions over time), state-only implementation is no longer exact. Thus direct action observation, required by the FSE, is replaced by a known model and update timing, exact state measurements, and, under the joint rank condition, memory of one past state.}

\subsection{Extension to Nonlinear Games}
\label{sec:nonlinear_solver}

For nonlinear dynamics $x_{t,i}=f_{t,i}(x_{t,i-1},[u_t^{1:i},u_{t-1}^{i+1:N}])$
and general twice-differentiable stage costs $l_t^i$, the cost-to-go is no
longer quadratic, so the closed-form recursion derived above does not apply. We therefore extend our method using an iterative linear-quadratic
approximation, following the general approach of iLQR~\cite{li2004iterative}
and ILQGames~\cite{fridovich2020efficient}. At each iteration, we linearize the dynamics and quadratize the costs around the interleaved state and action trajectories, solve the resulting local Interleaved Dynamic Game, and update the nominal trajectory. We demonstrate this nonlinear solution in Sec.~\textcolor{black}{\ref{sec:phase}}. The implementation is provided in the accompanying code repository.\footnote{\texttt{\textcolor{black}{github.com/jamesjingqili/InterleavedGames.jl}}\textcolor{black}{, which includes scripts reproducing every figure and number in Sec.~\ref{sec:experiment}.}}

\section{Experiments}
\label{sec:experiment}

\begin{figure*}[t!]
\centering
\begin{minipage}[c]{0.75\textwidth}
\includegraphics[width=\textwidth]{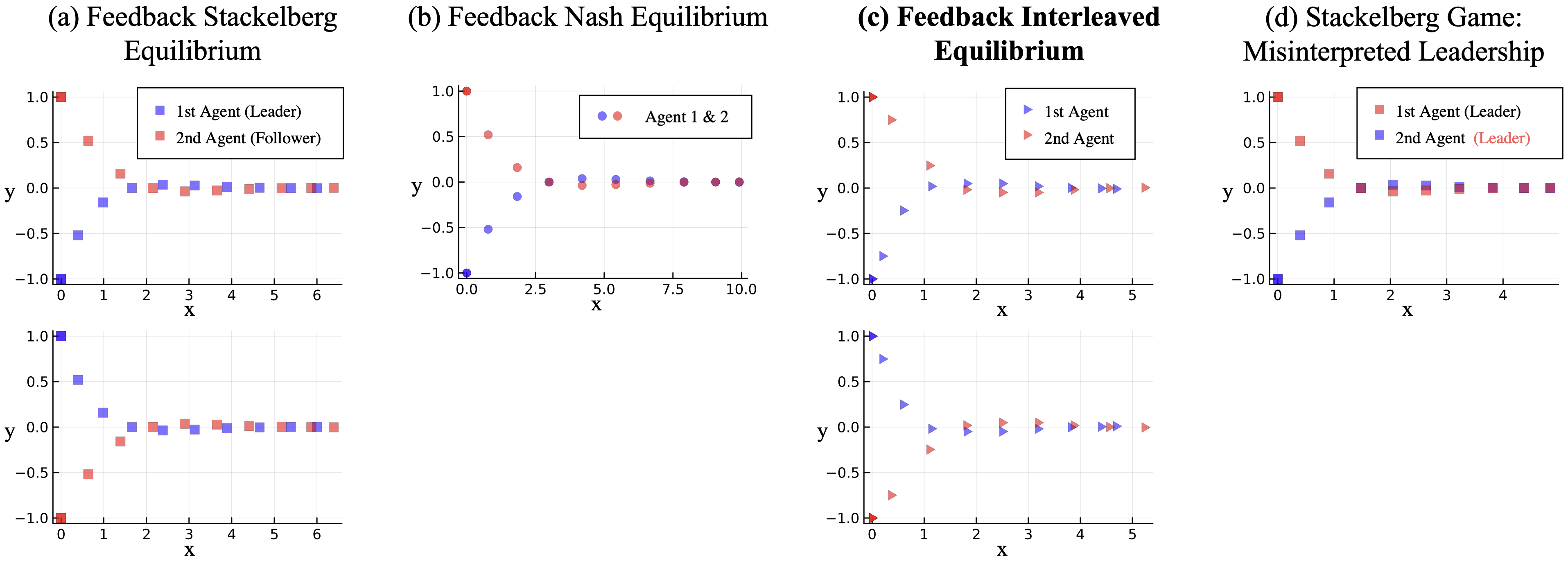}
\end{minipage}
\begin{minipage}[c]{0.24\textwidth}
\caption{\footnotesize\textbf{Comparison between the solutions of the game models for the two-agent game in Section \ref{sec:experiment}}, where an agent receives a lower stage cost when it is ahead of the other agent along the $x$-axis. \textcolor{black}{Agents~1 and~2 start at (0, -1) and (0, 1), respectively, }with zero velocity. (a) Feedback Stackelberg Equilibrium (FSE). (b) Feedback Nash Equilibrium. (c) The proposed Feedback Interleaved Equilibrium. (d) Under the Stackelberg game setup, both agents execute the leader strategy under misinterpreted leadership.}
\label{fig:main-comparison}
\end{minipage}
\end{figure*}

In this section, we evaluate the Interleaved Dynamic Game in linear and nonlinear two-agent games against feedback Nash and
Stackelberg solutions based on \cite{bacsar1998dynamic}. \textcolor{black}{All experiments run on an Apple M2 (8\,GB RAM) in Julia~1.12; each LQ solution takes under 0.3\,ms, and each nonlinear solution converges in at most 13 iterations (about 13\,ms).
}

\subsection{Symmetric Lane Merge Game}
\label{sec:lane}
\revise{Each agent $j\in\{1,2\}$ has state
$x^j=[\mathrm{x}^j,\mathrm{y}^j,v_x^j,v_y^j]^\top$ and control
$u^j=[a_x^j,a_y^j]^\top$. The dynamics are double integrators in each axis,
with $\delta t=1.0$ between consecutive interleaved updates. All solutions span 10\,s (5 interleaved stages, 10 Nash or Stackelberg stages). Each interleaved agent acts every 2 s and each Nash or Stackelberg agent every 1 s.}

\revise{We consider agent~1's stage cost
$(\mathrm{x}^1-\mathrm{x}^2-1)^2+(\mathrm{y}^1)^2+(v_x^1)^2+(v_x^2)^2+(a_x^1)^2 + (a_y^1)^2,
$
with an analogous cost for agent~2 obtained by swapping the agent indices.
These costs encourage both agents to converge to the $\mathrm{x}$-axis while
competing for the leading position with unit separation.}

The example is intentionally designed to be symmetric yet competitive, so the equilibrium
behavior depends strongly on the information structure. In the Stackelberg setup, the follower consistently benefits by observing and responding to the leader's action, ultimately securing the advantageous leading position in the $\mathrm{x}$-direction (Fig. \ref{fig:main-comparison}(a)). Conversely, in the Nash setup, the symmetry in initial conditions, feedback structure, and simultaneous action updates results in neither agent securing a superior position (Fig. \ref{fig:main-comparison}(b)).

\revise{In the interleaved game model, the second-moving agent leads at the end of the horizon, whereas the first mover leads at the start and the agents are tied in between (Fig. \ref{fig:main-comparison}(c)). Despite symmetry in the feedback policy structure, the asynchronous updates introduced by interleaving actions break the symmetry inherent in the simultaneous action update assumption. Thus, asymmetric outcomes can emerge without imposing explicit leader--follower feedback roles.}


\revise{In the Stackelberg framework, if both agents mistakenly identify themselves as leaders, their trajectory resembles the Nash outcome but is not an equilibrium: a single deviation can lower an agent's cost by 2.4\% (Fig.~2(d)).}

\begin{figure*}[t!]
\centering
\begin{minipage}[c]{0.75\textwidth}
    \centering
    \includegraphics[width=\linewidth]{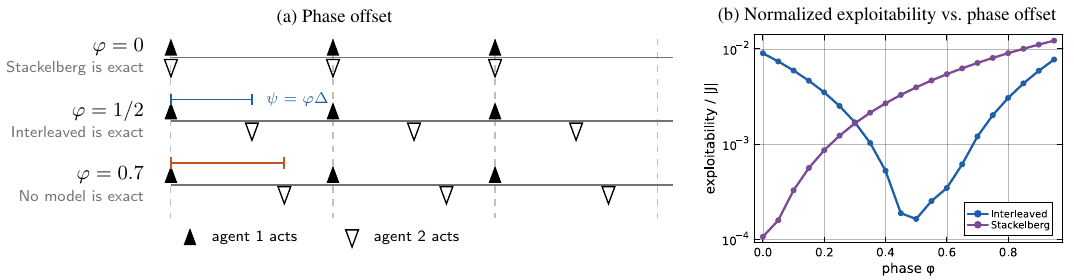}
\end{minipage}\hfill
\begin{minipage}[c]{0.24\textwidth}
    \caption{\footnotesize
    \textbf{Comparison between the two solutions for phase shift}.
    (a) Within each decision period, agent 2 updates
    \(\varphi\Delta\) time units after agent~1.
    (b) \revise{Exploitability under the realized phase offset.
    Each solution is least exploitable near its nominal timing, and 
    the Interleaved solution is less exploitable
    for $\varphi\ge0.31$.}}
    \label{fig:phase_shift}
\end{minipage}
\vspace{-1em}
\end{figure*}

\subsection{Robustness to Decision-Time Phase Shifts}
\label{sec:phase}
We next evaluate our nonlinear solver on a pursuit--evasion game, where agent~1 is the pursuer and agent~2 is the
evader. Both agents follow unicycle dynamics \cite[\S 13.2.4]{lavalle2006planning}. We compare the Interleaved Dynamic Game solution against the FSE solution, focusing on how the resulting strategies behave as the relative timing between the agents' decisions varies. \revise{FNE is omitted, since it assumes simultaneous updates.}

Both agents act with a common decision period $\Delta$, while agent~2 acts
with a temporal offset $\psi$ relative to agent~1:
$t_k^1 = k\Delta, \ 
t_k^2 = k\Delta+\psi=(k+\varphi)\Delta,
$
where $\varphi := \psi/\Delta \in [0,1)$ is the normalized phase offset and is
held fixed throughout each episode. Thus, $\varphi=0$ corresponds to
synchronous updates, matching the timing assumed by the Stackelberg
solution, whereas $\varphi=1/2$ corresponds to exact interleaving, matching
the nominal timing of the Interleaved Dynamic Game
(Fig.~\ref{fig:phase_shift}(a)). \textcolor{black}{We use $\Delta=0.2$\,s, a 2\,s horizon, and stage costs $\pm\|p^1-p^2\|^2+4\|u^j\|^2$ (pursuer $+$, evader $-$) with positions $p^j$ and terminal costs $\pm\|p^1-p^2\|^2$. The agents start at $(0,0)$ and $(1.5,0)$ with speed 2 and heading $\pi/2$. The Interleaved solution uses sub-step $\Delta/2$ and the FSE step $\Delta$; both are simulated at $\Delta/40$.
}
\revise{To quantify deviation from equilibrium under each realized phase offset, we report local \emph{exploitability}: the largest fraction of the cost that any agent can save by unilaterally perturbing one of its actions. For the trajectories $(\mathbf{x}^*,\mathbf{u}^*)$ under $\check{\pi}$, we define the local exploitability metric:}
\begin{equation}\hspace{-1em}
\begin{aligned}
\varepsilon(\check{\pi})
:=
\frac{1}{Z_{\max}}
\max_{i,t}&\max_{\left\|\tilde{u}_t^i-\check{\pi}_t^i(\cdot)\right\|_2 \le \delta}
\Big[\check{Z}_{t,i}(x_{t,i-1}^*,u_t^{1:i*},u_{t-1}^{i+1:N*})\\
&- \check{Z}_{t,i}(x_{t,i-1}^*,[u_t^{1:i-1*},\tilde{u}_t^i],u_{t-1}^{i+1:N*}) \Big],
\end{aligned}\label{eq:epsilon_pi}
\end{equation}
\revise{where $Z_{\max} := \max_j |\check{Z}_{0,j}(\cdot)|$ along $(\mathbf{x}^*,\mathbf{u}^*)$, and $\delta$ is a user-defined search radius; the FSE is scored analogously. We approximate the inner maximum by a damped Newton step with random and coordinate perturbations, each held for one decision period and scored on the running cost. The reported values are thus lower bounds. Lower exploitability means less incentive to deviate unilaterally.}

For the nonlinear game, we do not restrict $\delta$; we approximate the maximum in (16) by a damped Newton step together with random and coordinate perturbations, each held for one decision period and scored on the running cost, so the reported exploitability is a lower bound on the true value. Lower exploitability indicates less incentive for a unilateral deviation from the
current policy profile.

We \textcolor{black}{sweep $\varphi\in\{0,0.05,\dots,0.95\}$ }while keeping each policy fixed and evaluate
exploitability under the realized timing. \textcolor{black}{
Each agent in the Interleaved game
infers the other's latest action from two consecutive state measurements
(Prop.~\ref{prop:recon}), whereas the Stackelberg follower observes the
leader's current action, as its information structure requires. At its nominal
timing, each solution is close to an equilibrium: the exploitability is
$1.1\times10^{-4}$ for the Stackelberg solution at $\varphi=0$ and
$1.6\times10^{-4}$ for the Interleaved solution at $\varphi=1/2$, where the
nonzero values reflect the local LQ approximation of the nonlinear game. Away
from its nominal timing, the exploitability of each solution grows. }

\textcolor{black}{The
Stackelberg solution is less exploitable for $\varphi\le0.30$, and the
Interleaved solution for $\varphi\ge0.31$, by up to a factor of $24$ at
$\varphi=1/2$ (Fig.~\ref{fig:phase_shift}(b)). These results indicate that each solution is most accurate at the timing its
model assumes: the Stackelberg model when updates are nearly synchronous, and
the interleaved model when they are staggered.}


\section{Conclusion}
\revise{We introduced the Interleaved Dynamic Game, a formulation for asynchronous sequential decision-making with symmetric feedback policies and without asymmetric leader--follower action dependencies. For LQ games, we developed a dynamic-programming solution and established conditions under which past state observations suffice to replace direct action observations. We further extended the method to nonlinear games through iterative LQ approximations.}

\revise{Our experiments characterize properties of the proposed formulation. In the LQ lane-merge game, interleaved updates produced asymmetric outcomes despite symmetric feedback policies. In the nonlinear pursuit--evasion game, the Interleaved solution achieved lower exploitability than the Stackelberg baseline over a broad range of phase shifts, demonstrating robustness to decision-time mismatches. These results suggest that modeling state evolution between sequential decisions offers a practical alternative to Nash and Stackelberg formulations.}

\bibliographystyle{IEEEtran}
\bibliography{references}


\appendix
\subsection{Recursion for the cost-to-go matrices}
Let $w_{t,i}:=(u^{1:i}_t,u^{i+1:N}_{t-1})\in\mathbb{R}^m$ collect the inputs in force during sub-step $(t,i)$, and let $\xi_{t,i}:=(x_{t,i-1},w_{t,i})$, so that by \eqref{eq:lq_interleaved_dynamics}
\begin{equation*}
    x_{t,i}=A_t^i x_{t,i-1}+\mathbf{B}_t w_{t,i},\qquad \mathbf{B}_t:=[B_t^1,\dots,B_t^N].
\end{equation*}
Let $S_j\in\mathbb{R}^{m\times m_j}$ be the matrix that embeds agent $j$'s input into $w$, and $\Pi_j:=I-S_jS_j^\top$ the projection that removes it. Write the policy \eqref{eq:interleaved_feedback_policy} of agent $j$ as $u^j=K^j_x\,x+K^j_w\,w$, where $x$ is the state it measures, $w$ the inputs then in force, and the columns of $K^j_w$ for agent $j$'s own block are zero.

\emph{One sub-step.} If agent $j$ is the next to move after sub-step $(t,i)$, then $\xi$ at the next sub-step is $F\,\xi_{t,i}$ with
\begin{equation*}
    F=\begin{bmatrix} A_t^i & \mathbf{B}_t\\[2pt] S_jK^j_xA_t^i & \Pi_j+S_j\bigl(K^j_x\mathbf{B}_t+K^j_w\bigr)\end{bmatrix}.
\end{equation*}
The first row is the dynamics \eqref{eq:lq_interleaved_dynamics}; the second replaces agent $j$'s held input by its policy and keeps the others.

\emph{One full cycle.} Let $M_t^i$ be the product of the $N$ such matrices that carry $\xi_{t,i}$ to $\xi_{t+1,i}$, that is, through the moves of agents $i+1,\dots,N$ at stage $t$ and agents $1,\dots,i$ at stage $t+1$. All of these policies are already known when $(t,i)$ is solved, because the recursion runs backward over $t$ and, within a stage, from $i=N$ to $i=1$.

\emph{Cost-to-go.} With $E_t^i:=\begin{bmatrix}A_t^i & \mathbf{B}_t\\ 0 & S_i^\top\end{bmatrix}$, so that $E_t^i\xi_{t,i}=(x_{t,i},u_t^i)$, the cost-to-go \eqref{eq:state-action cost-to-go expression} is $\check Z_{t,i}=\tfrac12\,\xi_{t,i}^\top\hat Z_t^i\,\xi_{t,i}$ with
\begin{equation*}
    \hat Z_t^i = E_t^{i\top}\begin{bmatrix} Q_t^i & P_t^i\\ P_t^{i\top} & R_t^i\end{bmatrix}E_t^i + M_t^{i\top}\hat Z_{t+1}^i M_t^i,\qquad \hat Z_{T+1}^i:=0.
\end{equation*}

\emph{The hatted matrices.} Let $\tilde S_i:=\begin{bmatrix}0\\ S_i\end{bmatrix}$ select agent $i$'s own input from $\xi_{t,i}$, and let $T_i$ select the remaining components, which are exactly $z_t^i$ in \eqref{eq:quadratic_cost_to_go}. Then
\begin{equation*}
    \hat Q_t^i=T_i^\top\hat Z_t^i\,T_i,\qquad \hat P_t^i=T_i^\top\hat Z_t^i\,\tilde S_i,\qquad \hat R_t^i=\tilde S_i^\top\hat Z_t^i\,\tilde S_i,
\end{equation*}
and \eqref{eq:interleaved_feedback_policy} gives $u_t^{i*}=-(\hat R_t^i)^{-1}\hat P_t^{i\top}z_t^i$, which defines $K^i_x$ and $K^i_w$ for the next steps of the recursion. We verified numerically that this recursion reproduces the policies of our solver to machine precision, including for time-varying dynamics.

\subsection{Existence and uniqueness}
Suppose that, for all $t$ and $i$, the stage-cost matrix in (10) is positive
semidefinite and
$R^i_t + B^{i\top}_t Q^i_t B^i_t + P^{i\top}_t B^i_t + B^{i\top}_t P^i_t \succ 0$.
Then $\hat R^i_t \succ 0$ at every sub-step, so \eqref{eq:interleaved_feedback_policy} is the unique minimizer
and the equilibrium exists and is unique, with no coupled Riccati equations.
The proof is by backward induction on the recursion above:
$\hat Z^i_{t+1} \succeq 0$ implies $\hat Z^i_t \succeq 0$, and since
$E^i_t \tilde S_i = [B^{i\top}_t \;\; I]^\top$, the first term of $\hat Z^i_t$
contributes exactly
$R^i_t + B^{i\top}_t Q^i_t B^i_t + P^{i\top}_t B^i_t + B^{i\top}_t P^i_t$
to $\hat R^i_t$. The condition holds in particular when $P^i_t = 0$,
$Q^i_t \succeq 0$ and $R^i_t \succ 0$.

\subsection{State-only implementation under noise and model error}
We test Proposition~1 on the lane-merge game of Sec.~V-A. At every update,
each agent measures the state with additive Gaussian noise of standard
deviation $\sigma$ and applies its equilibrium policy to that measurement. We
compare two implementations that receive the same noisy measurements: one is
given the other agent's true input, and the other reconstructs it from two
consecutive measurements as in Proposition~1(b). 

All numbers are averages over
20{,}000 runs of the 10\,s game. The reconstruction error is $\sqrt{2}\,\sigma$
per input channel and does not accumulate, since only two measurements are
used. At $\sigma = 0.01$, the agents' costs rise by 0.15\% and 0.14\% with the
true input and by 0.19\% and 0.18\% with the reconstructed one; across noise
levels, reconstruction adds roughly 30\% to the cost increase that measurement
noise already causes. When each input gain of the true plant is perturbed by a
random 10\% while the agents keep the nominal model, the costs rise by 0.21\%
and 0.25\% with the true input and by 0.07\% and 0.12\% with the reconstructed
one, since the reconstruction returns the input as it actually acted on the
state. The pseudo-inverse amplifies noise as $\|\mathbf{B}^+\| \propto
1/\delta t$: the reconstruction error grows tenfold from $\delta t = 1$ to
$\delta t = 0.1$, while the cost caused by reconstruction falls from
$4.4\times10^{-4}$ to $2.2\times10^{-5}$ of the nominal cost.


\subsection{Cost comparison in the lane-merge game}
Table~\ref{tab:cost} reports each agent's time-integrated cost on a common 1\,s grid. Here
the Nash and Stackelberg agents act every 2\,s and hold their inputs in
between, as the interleaved agents do, so the control rate is matched; this
differs from Fig.~2, where they act every 1\,s. The profile in which both
agents believe they lead has the lowest combined cost but is not an
equilibrium: a unilateral single-action deviation lowers an agent's cost by
10.6\% in this setup (2.4\% in the setup of Fig.~2(d)), whereas the three
equilibria have zero exploitability under their own stage costs.

\begin{table}[h]
    \centering
    \begin{tabular}{lrrr}
        \hline
        Profile & $J^1$ & $J^2$ & Exploitability \\
        \hline
        Feedback interleaved equilibrium & 9.75 & 9.72 & 0 \\
        Feedback Stackelberg equilibrium & 16.09 & 5.04 & 0 \\
        Feedback Nash equilibrium & 27.61 & 27.61 & 0 \\
        Stackelberg, both believe they lead & 7.26 & 7.26 & 0.106 \\
        \hline
    \end{tabular}
        \caption{\footnotesize Lane merge, 10\,s horizon. Time-integrated cost of each agent; Nash and Stackelberg agents act every 2\,s. Exploitability is evaluated under each profile's own stage cost.}
    \label{tab:cost}
\end{table}

\end{document}